\documentclass[11pt,a4paper]{article}
\usepackage[T1]{fontenc}
\usepackage[utf8]{inputenc}
\usepackage[margin=25mm]{geometry}
\usepackage{amsmath,amssymb,bm}
\usepackage{graphicx}
\usepackage{microtype}
\usepackage[colorlinks=true,allcolors=blue]{hyperref}
\newcommand{\avg}[1]{\overline{#1}}
\title{Spontaneous phonon rotation in nonmagnetic $\mathcal P$- and $\mathcal T$-symmetric crystals}
\author{Zixun Wang and Andrew M. Rappe\thanks{Correspondence: \href{mailto:rappe@sas.upenn.edu}{rappe@sas.upenn.edu}}\\[0.4em]
\small Department of Chemistry, University of Pennsylvania,\\
\small Philadelphia, Pennsylvania 19104-6323, USA}
\date{}
\begin{document}
\maketitle

\noindent\textbf{%
Atomic vibrations can carry angular momentum. Here we show that a linearly polarized field, which has no handedness, can induce spontaneous lattice rotation through anharmonicity in a nonmagnetic crystal whose equilibrium state preserves inversion and time-reversal symmetry. For a degenerate infrared-active phonon pair, the driven vibration modulates the transverse restoring force, and we derive closed-form conditions for transverse amplification and for stable, mirror-related rotations with opposite angular momenta. First-principles potentials and direct Born--Oppenheimer dynamics of rocksalt MgO yield rotation carrying $1.6$--$2.1\hbar$ per primitive cell at damping rates guided by measured linewidths. We further predict an optical signature: in an ideal thin film, the reflected circular polarization degree directly measures the normalized imbalance of the two circular phonon components and reverses sign with the lattice rotation.}

Atomic vibrations can carry angular momentum~\cite{ZhangNiu2014,JuraschekSpaldin2019,Tauchert2022}. Time-reversal symmetry ($\mathcal T$) forces the equilibrium average to vanish~\cite{Hamada2018}. In a nonmagnetic crystal that also preserves spatial inversion ($\mathcal P$), each nondegenerate phonon mode has zero net vibrational angular momentum~\cite{Coh2023}. A suitable degenerate phonon doublet can nevertheless support circular superpositions with opposite angular momenta. Generating a net angular momentum in such a crystal therefore requires driving it away from this symmetric equilibrium.

Previous work has explored magnetic spin--phonon coupling~\cite{ZhangNiu2014}, chiral phonons in inversion-broken lattices~\cite{ZhangNiu2015,Zhu2018,Ueda2023}, and thermal-gradient-induced angular momentum~\cite{Hamada2018,Zhang2025}. Coherent excitation of infrared modes can also generate ionic rotations and effective magnetic fields~\cite{Nova2017,Juraschek2017}. Recent experiments have further demonstrated phonon-driven magnetization and magnetic switching~\cite{Luo2023,Basini2024,Davies2024}. More broadly, nonlinear phononics exploits anharmonic mode coupling for light-driven lattice control~\cite{Forst2011,Subedi2014,Mankowsky2014,Nicoletti2016,Li2019STO}. Purely mechanical spontaneous rotation also has precedents in forced strings~\cite{Miles1965} and sliding nanotubes~\cite{Zhang2009}. Spin--phonon feedback provides a route to spontaneous phonon chirality under a mirror-preserving, linearly polarized drive~\cite{Ren2024}. In the case considered here, the field is linearly polarized and the crystal is nonmagnetic and centrosymmetric, so neither prescribes a handedness. We explore how lattice anharmonicity alone can make the lattice rotate.

Here we show that quartic lattice anharmonicity can destabilize linearly driven motion and sustain a mirror-breaking rotating state even in a nonmagnetic crystal with inversion and time-reversal symmetry at equilibrium. The drive and dissipation both obey a crystal mirror symmetry that exchanges the two rotation directions, yet the anharmonically induced instability allows for a small perturbation to select either branch. We derive analytical conditions for their onset and stability in a minimal model of a degenerate infrared-active phonon pair. First-principles calculations and direct Born--Oppenheimer dynamics establish this mechanism for the spatially uniform $\Gamma$-mode optical vibrations of MgO.

\section*{A minimal lattice mechanism}

We consider an odd-parity infrared-active optical doublet with degenerate harmonic angular frequency $\omega_0$. We choose orthogonal unit vectors $\mathbf e_1$ and $\mathbf e_2$ along the two mode-charge directions and define $\mathbf e_3=\mathbf e_1\times\mathbf e_2$. Its mass-weighted coordinates $Q_1$ and $Q_2$ are normalized per primitive cell, so that the kinetic energy is $(\dot Q_1^2+\dot Q_2^2)/2$. A linearly polarized internal field drives $Q_1$ and preserves a mirror acting as $Q_2\mapsto-Q_2$. Inversion maps $(Q_1,Q_2)$ to $(-Q_1,-Q_2)$ and forbids cubic terms within this odd-parity doublet. We consider a mode pair whose symmetry permits only the isotropic quartic invariant $(Q_1^2+Q_2^2)^2$, for example a pair transforming as an in-plane vector under threefold or sixfold rotations. In rocksalt MgO, the infrared-active $T_{1u}$ triplet splits, for propagation along $[111]$, into a longitudinal mode and a degenerate transverse pair. Restricted to the transverse plane, its quartic potential takes this isotropic form, while the longitudinal coordinate couples to the pair through anharmonic terms that we treat explicitly below. Writing $V$ for the lattice potential energy per primitive cell, $r=\sqrt{Q_1^2+Q_2^2}$ for the radial mode coordinate and $\lambda\ne0$ for the quartic coefficient of either sign gives
\begin{equation}
\begin{aligned}
 &V = \tfrac12\omega_0^2r^2+\lambda r^4,\\[3pt]
 &\ddot Q_1+\gamma\dot Q_1+(\omega_0^2+4\lambda r^2)Q_1
   = Fw(t)\cos\Omega t,\\[3pt]
 &\ddot Q_2+\gamma\dot Q_2+(\omega_0^2+4\lambda r^2)Q_2
   = 0 .
\end{aligned}
\label{eq:model}
\end{equation}
For $\lambda<0$, higher order terms are required, to bound the energy at large displacement. Here $F=ZE_0$ is the mode-force amplitude, $Z$ the mode effective charge along the field, $E_0$ the internal field amplitude, $\Omega$ the drive angular frequency, and $w(t)$ a dimensionless envelope. The phenomenological phonon damping rate $\gamma$ is related to the finite phonon lifetime. We take it to be constant and equal for the two modes~\cite{Ren2024}.

Let $\mathbf e_{\kappa s}$ be the real mass-weighted eigenvector on atom $\kappa$ for mode $s=1,2$. We normalize these vectors as $\sum_\kappa\mathbf e_{\kappa s}\cdot\mathbf e_{\kappa s'}=\delta_{ss'}$. With $\mathbf e_3$ normal to the two mode-charge directions, the dimensionless geometric factor $\Lambda=\sum_\kappa(\mathbf e_{\kappa1}\times\mathbf e_{\kappa2})\cdot\mathbf e_3$ converts mode-space circulation to atomic angular momentum. The angular momentum per primitive cell along this axis is $L_\parallel\equiv\mathbf L\cdot\mathbf e_3=\Lambda(Q_1\dot Q_2-Q_2\dot Q_1)$~\cite{ZhangNiu2014}, and is nonzero only if $\Lambda\ne0$. The mirror reverses $L_\parallel$ while leaving the forcing unchanged.

\begin{figure}[htbp]
\centering
\includegraphics[width=136mm]{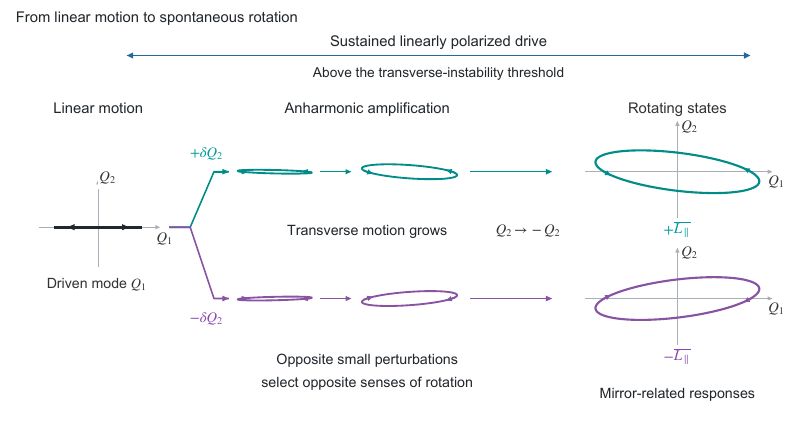}
\caption{\textbf{Spontaneous rotation under a linearly polarized drive.} The field drives linear motion along $\mathbf e_1$. Above the transverse-instability drive threshold, quartic lattice anharmonicity amplifies a small transverse perturbation $\delta Q_2$. Opposite perturbations lead to mirror-related rotating responses with opposite cycle-averaged angular momenta $\pm\avg{L_\parallel}$. The mirror operation $Q_2\mapsto-Q_2$ reverses both the orbit tilt and its circulation while preserving the drive. The final ellipses are a computed periodic orbit of the two-mode model and its mirror image, drawn with equal $Q_1$ and $Q_2$ scales.}
\label{fig:rotation-mechanism}
\end{figure}

The cross term $2\lambda Q_1^2Q_2^2$ supplies the instability mechanism illustrated in Fig.~\ref{fig:rotation-mechanism}. Under sustained driving, $w=1$, we first consider a linearly polarized periodic response along the drive direction, $Q_1=Q_1^{(0)}(t)$ and $Q_2=0$. A small transverse displacement perturbation $\delta Q_2(t)$ satisfies
\begin{equation}
 \delta\ddot Q_2+\gamma\delta\dot Q_2+
 [\omega_0^2+4\lambda \bigl(Q_1^{(0)}(t)\bigr)^2]\delta Q_2=0 .
 \label{eq:transverse}
\end{equation}
For a response dominated by the drive frequency, $Q_1^{(0)}(t)\approx A\cos(\Omega t-\phi)$, where $A$ is the oscillation amplitude of the mass-weighted coordinate and $\phi$ is its phase lag relative to the drive. The transverse stiffness then contains a constant shift and a modulation at $2\Omega$. This modulation can parametrically amplify transverse motion even though the field does not directly drive it. The growing motion feeds back on $Q_1$ through the same quartic interaction. An exactly planar initial condition remains planar, so selecting a sense of rotation requires a perturbation.

\section*{Threshold for transverse amplification}

To determine when the linearly polarized response becomes unstable and rotating states emerge, we derive equations for the slowly varying phonon amplitudes. We consider the weak-damping, weakly nonlinear, near-resonance regime. Taking $A$ as the characteristic oscillation amplitude of the mass-weighted phonon coordinates, the ratios $\gamma/\Omega$, $|\Omega^2-\omega_0^2|/\Omega^2$, $|\lambda|A^2/\Omega^2$ and $F/(\Omega^2A)$ are small and of the same order. We write $Q_1(t)=\operatorname{Re}[a_1(t)e^{-i\Omega t}]$ and $Q_2(t)=\operatorname{Re}[a_2(t)e^{-i\Omega t}]$, where the complex amplitudes $a_1(t)$ and $a_2(t)$ describe the slowly varying amplitudes and phases. Retaining the resonant terms gives the rotating-wave approximation~\cite{Sanders2007} (Supplementary Information, Sec.~\ref{sec:amplitude}).

We define the dimensionless circular amplitudes $b_\pm=\sqrt{|\lambda|/(\gamma\Omega)}(a_1\mp ia_2)$. For $\Lambda>0$, $b_+$ denotes the circular component carrying positive angular momentum $L_\parallel$. We measure time in units of the amplitude decay time, $\tau=\gamma t/2$, and scale the amplitudes so that their squared magnitudes measure nonlinear frequency shifts relative to damping. This gives
\begin{equation}
 \frac{db_\pm}{d\tau}
 =(-1+i\delta)b_\pm-i\varsigma(n_\pm+2n_\mp)b_\pm+ip,
 \qquad n_\pm=|b_\pm|^2 .
 \label{eq:circular}
\end{equation}
The four terms describe damping, detuning, nonlinear frequency shifts and driving, respectively. Here $\delta=(\Omega^2-\omega_0^2)/(\gamma\Omega)$ is the normalized detuning, $p=F\sqrt{|\lambda|}/(\gamma\Omega)^{3/2}$ the normalized drive amplitude, and $\varsigma=\operatorname{sgn}\lambda$ the sign of the quartic coefficient. The linearly polarized field drives both circular components equally. Their nonlinear frequency shifts depend on both intensities, allowing an initially balanced response to become unstable and develop a net angular momentum.

For motion along the drive, the two circular amplitudes are equal, $b_+=b_-=b$, with intensity $n=|b|^2$ satisfying $p^2=n[1+(\delta-3\varsigma n)^2]$. We test the stability of this response against a small transverse perturbation, which enters the circular components with opposite signs, $\delta b_+=-\delta b_-$. Linearizing Eq.~\eqref{eq:circular} about this state gives two transverse growth exponents (Supplementary Information, Sec.~\ref{sec:amplitude}). The one with the larger real part is
\[
 \sigma_T=\frac{\gamma}{2}\left[-1+\sqrt{n^2-(\delta-2\varsigma n)^2}\right].
\]
The perturbation grows when $\operatorname{Re}\sigma_T>0$: parametric amplification then overcomes damping and destabilizes the linear motion. Writing $n_{\rm lo}$ and $n_{\rm hi}$ for the lower and upper intensity boundaries, respectively, this requires
\begin{equation}
 \varsigma \delta>\sqrt3,\qquad
 n_{\rm lo}<n<n_{\rm hi},\qquad
 n_{\rm lo,hi}=\frac{2\varsigma \delta\mp\sqrt{\delta^2-3}}{3}.
 \label{eq:threshold}
\end{equation}
The detuning must have the same sign as the quartic coefficient and exceed a damping-dependent magnitude, $\varsigma(\Omega-\omega_0)>\sqrt3\,\gamma/2$ near resonance. The finite intensity interval expresses a competition between amplification of transverse motion, damping and the nonlinear frequency shift. Within the amplitude equations, longitudinal perturbations remain stable throughout the transverse instability interval.

For $\varsigma \delta>\sqrt3$, the relation $p^2=n[1+(\delta-3\varsigma n)^2]$ is the Duffing response of a single driven mode. Over a range of drives, the same $p^2$ admits three linear responses, a low- and a high-amplitude one separated by an intermediate response that is unstable even to longitudinal perturbations. The transverse-instability interval of Eq.~\eqref{eq:threshold} lies entirely on the high-amplitude response, so the low-amplitude response remains stable against transverse motion up to the upper fold of its Duffing branch, where it ends (Supplementary Fig.~\ref{fig:duffing}).

At the lower boundary, the normalized threshold drive $p_c$ obeys $p_c^2=n_{\rm lo}[1+(\delta-3\varsigma n_{\rm lo})^2]$. The corresponding dimensional force amplitude is $F_c=(\gamma\Omega)^{3/2}p_c/\sqrt{|\lambda|}$. At fixed normalized detuning and $\Omega\simeq\omega_0$, weaker damping therefore reduces the required force as $\gamma^{3/2}$. The longitudinal oscillation amplitude at onset, $A_c$, obeys $A_c^2=(\gamma\Omega/|\lambda|)n_{\rm lo}$, linking the threshold to the displacement range over which the quartic description must hold.

\section*{Mirror-related rotating states}

A rotating response is a stationary solution of Eq.~\eqref{eq:circular} with unequal circular intensities. Introducing their mean $I=(n_++n_-)/2$ and imbalance $D=(n_+-n_-)/2$ gives
\begin{equation}
 \begin{aligned}
 D^2&=-1-\delta^2+4\varsigma I\delta-3I^2,\\
 p^2&=2(3I-\varsigma \delta)[1+(2I-\varsigma \delta)^2].
 \end{aligned}
 \label{eq:branches}
\end{equation}
Physical rotating solutions require $D^2>0$ and $3I>\varsigma \delta$. Each admissible solution occurs as a pair $D=\pm|D|$, with the same drive and detuning. The phases are fixed by the stationary equations, and the motion traces an ellipse. Its cycle-averaged angular momentum is $\avg{L_\parallel}=\Lambda\gamma\Omega^2D/(2|\lambda|)$ within the rotating-wave approximation, where the overbar denotes an average over one drive period $2\pi/\Omega$. Equation~\eqref{eq:branches} is derived in Supplementary Information, Sec.~\ref{sec:rotating}.

The field supplies this angular momentum. Equation~\eqref{eq:model} gives
\begin{equation}
 \dot L_\parallel=-\gamma L_\parallel-\Lambda Fw(t)Q_2\cos\Omega t .
 \label{eq:torque}
\end{equation}
The radial lattice force exerts no mode-space torque, so in a steady rotating state the correlation between the transverse displacement and the applied force supplies the torque that balances damping. Reflection reverses both this correlation and $L_\parallel$, so the drive sustains either rotation without prescribing its sign.

\begin{figure}[htbp]
\centering
\includegraphics[width=\linewidth]{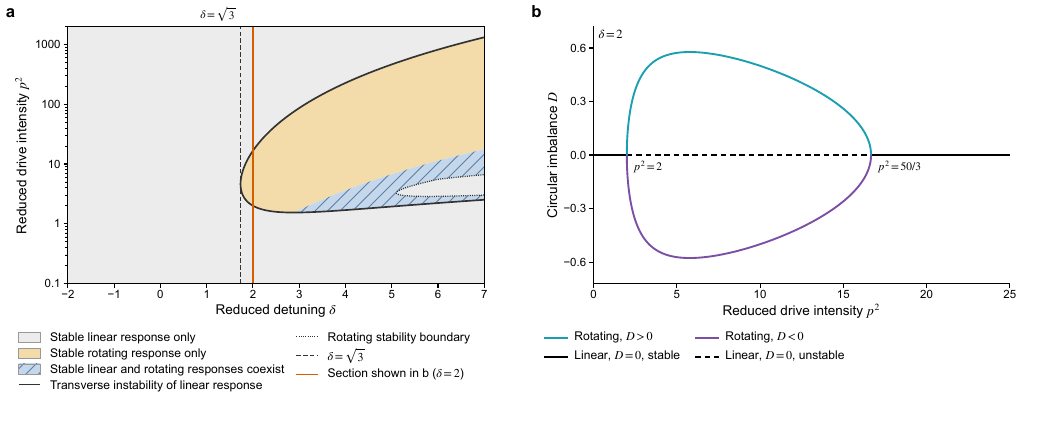}
\caption{\textbf{Existence and stability of rotating responses.} \textbf{a}, Response map of the rotating-wave amplitude equations for hardening anharmonicity ($\lambda>0$), as a function of reduced detuning $\delta$ and reduced drive intensity $p^2$. Grey, yellow and hatched blue regions contain only stable linear responses, only stable rotating responses, or both, respectively. Colours classify locally stable fixed points of the amplitude equations. The black solid curves mark transverse-instability boundaries of the linear response; dotted curves mark additional stability boundaries of rotating responses. The dashed vertical line is $\delta=\sqrt3$, and the orange line selects $\delta=2$. \textbf{b}, Circular imbalance $D$ vs reduced drive $p^2$ for $\delta=2$. The two stable rotating branches have opposite $D$ and hence opposite angular momenta, $\avg{L_\parallel}=\Lambda\gamma\Omega^2D/(2|\lambda|)$. They meet the linear response at $p^2=2$ and $50/3$. Solid and dashed lines denote stable and unstable solutions, respectively. Where multiple linear solutions overlap at $D=0$, a solid line indicates that at least one is locally stable.}
\label{fig:theory-map}
\end{figure}

We determine the local stability of each rotating state by linearizing Eq.~\eqref{eq:circular} about it and applying the Routh--Hurwitz criterion~\cite{Hurwitz1895} to the resulting quartic characteristic polynomial, which yields closed-form necessary and sufficient conditions (Supplementary Information, Sec.~\ref{sec:rotating}). The mirror operation maps one rotating state onto the other, so the two are equally stable. Figure~\ref{fig:theory-map}a summarizes the locally stable responses for hardening anharmonicity. Stable linear and rotating responses can coexist, making the final response dependent on the initial state and driving protocol. At $\delta=2$, the mirror-related rotating branches are stable for $2<p^2<50/3$ and merge with the linear response at the two boundaries (Fig.~\ref{fig:theory-map}b).

The minimal model omits coupling to other optical coordinates and anharmonicity beyond quartic order. We test both in MgO.

\section*{First-principles realization in MgO}

We investigate the driven lattice dynamics of MgO using a model parametrized by first-principles calculations and direct Born--Oppenheimer molecular dynamics (BOMD). Both routes use Kohn--Sham density-functional theory~\cite{HohenbergKohn1964,KohnSham1965}, implemented in Quantum ESPRESSO 7.0~\cite{Giannozzi2017}, with the Perdew--Burke--Ernzerhof (PBE) functional~\cite{PBE1996} and scalar-relativistic optimized norm-conserving Vanderbilt pseudopotentials~\cite{Hamann2013}. Numerical settings are given in Methods.

\begin{figure}[htbp]
\centering
\includegraphics[width=\linewidth]{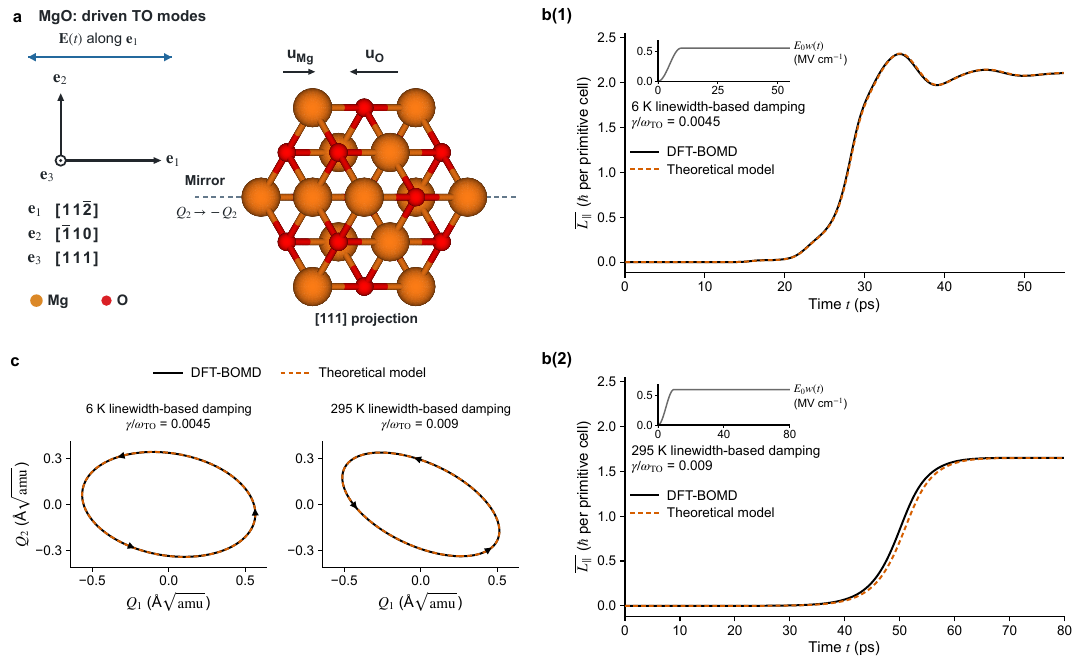}
\caption{\textbf{Driven phonon rotation in MgO.} \textbf{a}, Rocksalt structure viewed along $[111]$, with the transverse axes $\mathbf e_1\parallel[11\bar2]$ and $\mathbf e_2\parallel[\bar110]$. Mg and O move oppositely. The dashed line marks the trace of the mirror plane that preserves the drive and maps $Q_2\mapsto-Q_2$. \textbf{b(1), b(2)}, Angular momentum per primitive cell, averaged over each complete drive period, from DFT-BOMD (black solid) and the theoretical model (orange dashed). The damping ratios are $\gamma/\omega_{\rm TO}=0.0045$ and $0.009$, respectively, chosen to approximate the experimental TO linewidths at 6 and 295 K~\cite{Sun2008}. The internal field amplitudes are $E_0=0.552$ and $0.591~\mathrm{MV\,cm}^{-1}$, respectively. Both drives have $\Omega=1.016\omega_{\rm TO}$ and a $\sin^2$ envelope rising over $9.66$ ps before remaining constant (insets). Each pair uses the same initial state, linear longitudinal depolarization, and damped Verlet step of $0.968$ fs. The initial velocities vanish, with $(Q_1,Q_2,Q_3)=(0,10^{-3},0)~\text{\AA}\sqrt{\mathrm{amu}}$. No time shifts are applied. The simulations retain uniform optical motion at a fixed lattice with constant damping and no thermal fluctuations; the temperature labels refer to the linewidth data. \textbf{c}, Late-time orbits over a common complete drive period for each pair: $54.827$--$54.917$ ps (left) and $79.822$--$79.912$ ps (right). Both coordinate axes have equal scales. }
\label{fig:mgo-dynamics}
\end{figure}

Rocksalt MgO is a nonmagnetic, centrosymmetric insulator with space group $Fm\bar3m$~\cite{Hazen1976}. MgO preserves both inversion and time-reversal symmetry in equilibrium. Structural optimization yields a lattice constant of $a=4.253$~\AA. For a phonon wavevector approaching $\Gamma$ along $[111]$, density-functional perturbation theory~\cite{Baroni2001} gives two degenerate, infrared-active transverse optical modes at $366.6~\mathrm{cm}^{-1}$ and a longitudinal optical mode at $680.7~\mathrm{cm}^{-1}$. We choose the transverse coordinates along $\mathbf e_1\parallel[11\bar2]$ and $\mathbf e_2\parallel[\bar110]$, with $\mathbf e_3\parallel[111]$. Each optical coordinate describes opposite Mg and O displacements with a stationary centre of mass (Fig.~\ref{fig:mgo-dynamics}a). Inversion and the threefold rotational symmetry about $[111]$ constrain the transverse quartic potential to the radial form of our two-mode theory. A linearly polarized field along $\mathbf e_1$ drives one transverse mode while preserving the mirror symmetry $Q_2\mapsto-Q_2$, allowing the two opposite senses of rotation to emerge without a preferred handedness imposed by the drive.

 We describe the dynamics using the three mass-weighted optical coordinates $\boldsymbol q=(Q_1,Q_2,Q_3)$. These are the components, in the frame defined above, of $\mathbf Q=\sqrt{\mu}(\mathbf u_{\rm Mg}-\mathbf u_{\rm O})$, where $\mathbf u_{\rm Mg}$ and $\mathbf u_{\rm O}$ are displacements from equilibrium. The atomic masses $M_{\rm Mg}$ and $M_{\rm O}$ define the reduced mass $\mu=M_{\rm Mg}M_{\rm O}/(M_{\rm Mg}+M_{\rm O})=9.648~\mathrm{amu}$. With the centre of mass fixed, the kinetic energy per primitive cell is $\dot{\boldsymbol q}^{\,2}/2$, and the equations of motion are
\begin{equation}
\ddot{\boldsymbol q}+\gamma\dot{\boldsymbol q}
+\nabla_{\boldsymbol q}V_{\rm eff}(\boldsymbol q)
=Z_{\rm mode}E_0w(t)\cos(\Omega t)\,(1,0,0)^{\mathsf T}.
\label{eq:mgo-motion}
\end{equation}
Here $V_{\rm eff}$ is the effective potential per primitive cell, $Z_{\rm mode}$ is the transverse mode effective charge, and the force acts on $Q_1$. The potential and mode charge are determined from first principles, while the constant damping rate $\gamma$ is chosen from experimental phonon linewidths. For the velocity-damping convention in Eq.~\eqref{eq:mgo-motion}, a weak-damping full width at half maximum $\Delta\tilde\nu$ in wavenumber units corresponds to $\gamma=2\pi c\Delta\tilde\nu$, where $c$ is the speed of light. Guided by the experimental MgO TO linewidths at 6 and 295 K~\cite{Sun2008}, we choose $\gamma/\omega_{\rm TO}=0.0045$ and $0.009$, respectively, where $\omega_{\rm TO}$ is the harmonic TO angular frequency of the fitted potential. The same damping acts on all three coordinates.

To obtain the lattice contribution $V_{\rm BO}$, we perform frozen-phonon DFT calculations, imposing transverse, longitudinal and mixed optical displacements at the optimized lattice constant. Each configuration provides an electronic ground-state energy and atomic forces, which we project onto the optical coordinates. We jointly fit the energy differences and projected forces by weighted linear least squares to a polynomial containing all independent invariants of the cubic point group $O_h$ through eighth order.

We reserve the Cartesian axes $x,y,z$ for the cubic directions $[100]$, $[010]$ and $[001]$. The same displacement vector satisfies $\mathbf Q=Q_1\mathbf e_1+Q_2\mathbf e_2+Q_3\mathbf e_3=Q_x\hat{\mathbf x}+Q_y\hat{\mathbf y}+Q_z\hat{\mathbf z}$. Define the cubic invariants $p_n=Q_x^n+Q_y^n+Q_z^n$ for $n=2,4,6$. The fitted Born--Oppenheimer potential energy per primitive cell is
\begin{equation}
\begin{aligned}
V_{\rm BO}={}&\tfrac12 k p_2+l_1p_2^2+l_2p_4\\
&+c_1p_2^3+c_2p_2p_4+c_3p_6\\
&+d_1p_2^4+d_2p_2^2p_4+d_3p_4^2+d_4p_2p_6,
\end{aligned}
\label{eq:mgo-potential}
\end{equation}
where $k$ is the harmonic coefficient and $l_i$, $c_i$ and $d_i$ are the quartic, sixth-order and eighth-order coefficients, respectively. This potential describes the uniform optical displacements at zero macroscopic electric field. We include the linear longitudinal depolarizing energy through $V_{\rm eff}=V_{\rm BO}+\tfrac12(\omega_{\rm LO}^2-\omega_{\rm TO}^2)Q_3^2$, where $\omega_{\rm TO}$ denotes the fitted harmonic angular frequency and $\omega_{\rm LO}$ is fixed by DFPT. This imposes the longitudinal electrical boundary condition $D_\parallel=0$, where $D_\parallel=\mathbf D\cdot\mathbf e_3$ is the electric displacement along $[111]$.

On the transverse plane, $p_4=r^4/2$, so the quartic term is radial, with a positive, hardening coefficient $\lambda_{\rm eff}=l_1+l_2/2=20.62~\mathrm{meV}\,\text{\AA}^{-4}\,\mathrm{amu}^{-2}$. The same invariant also contains $-(2\sqrt2/3)\,Q_3(Q_1^3-3Q_1Q_2^2)$, which couples the longitudinal coordinate to the transverse pair.

The driving force is obtained from the DFPT Born effective charges, which are held fixed during the dynamics. The drive frequency is $\Omega=1.016\omega_{\rm TO}$. The field is turned on smoothly with a $\sin^2$ envelope and then held at constant amplitude.

For $\gamma/\omega_{\rm TO}=0.0045$ and $0.009$, we use internal field amplitudes $E_0=0.552$ and $0.591~\mathrm{MV\,cm}^{-1}$, respectively. The ions start from rest with a small transverse displacement.

With the fitted quartic coefficient, these drives correspond to reduced detunings $\delta=7.06$ and $3.53$ and reduced drive intensities $p^2=22.7$ and $3.2$. At such detunings, a response starting from rest follows the low-amplitude linear branch, which remains stable against transverse motion up to the upper fold of its Duffing branch, at $p^2\simeq18.1$ and $2.6$ in the rotating-wave theory. Beyond the fold, the low-amplitude branch no longer exists. At these drives the high-amplitude branch already lies inside the transverse-instability interval, so the onset from rest is set by the fold rather than by $p_c$ (Supplementary Fig.~\ref{fig:duffing}). The corresponding three-coordinate thresholds at this frequency, $p^2=18.7$ and $2.7$, lie within 4\% of these folds, and both drives exceed them by 10\% in field amplitude. Above the fold, the rotating states are the only stable responses of the amplitude equations, so rotation develops from rest.

Under constant driving, we refine periodic responses of the fitted-potential model by a Newton shooting method and assess their local stability using Floquet analysis~\cite{Kuznetsov2004}.

To isolate the role of the LO mode coordinate, we also simulate a reduced MgO model retaining only $Q_1$ and $Q_2$, with $Q_3=0$, and all transverse terms through eighth order of the fitted potential. This reduced model also supports rotating periodic orbits that are locally stable under Floquet analysis, so the longitudinal coordinate is not required for rotation. Both MgO descriptions reproduce the onset predicted by the analytical two-mode theory. Scanning the drive frequency at $\gamma/\omega_{\rm TO}=0.001$, $0.0045$, $0.0066$ and $0.009$, the lowest threshold occurs at $(\Omega-\omega_{\rm TO})/\gamma=1.25$--$1.52$, close to the rotating-wave value $5/(2\sqrt3)\simeq1.44$. The minimum threshold force scales as $\gamma^{1.56}$ without and $\gamma^{1.43}$ with the longitudinal coordinate, close to the predicted $\gamma^{3/2}$. At $\gamma/\omega_{\rm TO}=0.001$, the minimum values of $p^2$ for onset from rest are $1.63$ and $1.48$ for the two- and three-coordinate models, respectively. Both lie within 6\% of the rotating-wave prediction $p_{\rm path,min}^2=8/(3\sqrt3)\simeq1.54$ (Supplementary Eq.~\eqref{eq:path-threshold-minimum}). The deviations grow with damping. Including $Q_3$ lowers the threshold force by 5--29\%, with a correction that also grows with damping. For the selected drive strengths above onset at $\gamma/\omega_{\rm TO}=0.0045$ and $0.009$, the models with two and three modes give steady angular momenta agreeing within 10\% in 30 of 32 pairs at matched frequency, damping and drive amplitude. Larger differences occur near onset, where they reflect the shifted threshold, and during buildup. Under matched preparation protocols and accurate numerical integration, the trajectories with three modes reach 90\% of their steady angular momenta within the respective observation windows, whereas those with two modes do not.

We then test the fitted-potential dynamics using direct BOMD~\cite{Arias1992,MarxHutter2009}, evaluating the interatomic forces from DFT at every time step in the two-atom primitive cell. The lattice is fixed at the same optimized value. The driving force and linear depolarizing field are added to the zero-macroscopic-field DFT forces, and damping is included in the ionic integrator. The initial state, drive, damping and integration scheme match those of the model calculations.

Both approaches develop rotating optical motion (Fig.~\ref{fig:mgo-dynamics}b). For the lower damping, the late-time angular momentum is $2.105\hbar$ per primitive cell in BOMD and $2.107\hbar$ in the model. For the higher damping, the corresponding values are $1.650\hbar$ and $1.648\hbar$. The late-time orbits also closely agree (Fig.~\ref{fig:mgo-dynamics}c). In both trajectories rotation requires sustained driving: at the lower damping, the angular momentum reaches 90\% of its late-time value after about 31~ps, which sets the minimum duration of a constant-amplitude drive.

We test the response beyond uniform motion using a six-atom supercell with a seeded finite-wavevector perturbation at $\gamma/\omega_{\rm TO}=0.0045$. The perturbation grows during startup and substantially reduces the uniform oscillation amplitude, but subsequently decays as rotation develops. Over 50--55 ps, the mean angular momentum of the uniform optical motion is $2.099\hbar$ per primitive cell, differing by approximately 0.3\% from the primitive-cell control, so rotation survives this perturbation under the tested protocol.

\section*{Discussion}

Lattice anharmonicity provides a route to spontaneous phonon rotation in nonmagnetic crystals that preserve inversion and time-reversal symmetry at equilibrium. A mirror-preserving linear drive amplifies transverse motion and sustains two rotating responses with opposite angular momenta. The amplitude equations share the self- and cross-phase modulation structure underlying symmetry breaking in equally pumped Kerr resonators~\cite{DelBino2017,Hill2020}. The analytical onset and stability criteria identify the roles of detuning, damping and nonlinear saturation, while first-principles MgO dynamics demonstrate the mechanism beyond the quartic approximation. The supercell test further shows that transient energy transfer into a finite-wavevector mode can coexist with the eventual establishment of rotation. These results identify nonmagnetic, centrosymmetric insulators with suitable infrared-active phonon pairs as candidates for light-induced vibrational angular momentum.

The rotating response also provides an optical signature. Consider a suspended, optically thin film illuminated along $\mathbf e_3$, with uniform phonon motion, equal in-plane mode charges and phonon-dominated reflection. The reflected field is proportional to the time derivative of the in-plane polarization, so its complex components along $\mathbf e_1$ and $\mathbf e_2$ at the drive frequency satisfy $\widetilde E_{r,1}\propto i\Omega a_1$ and $\widetilde E_{r,2}\propto i\Omega a_2$. Using the Stokes parameters~\cite{BornWolf1999}, we obtain the reflected degree of circular polarization
\begin{equation}
 c_r=\frac{2\operatorname{Im}(\widetilde E_{r,1}^{*}\widetilde E_{r,2})}
 {|\widetilde E_{r,1}|^2+|\widetilde E_{r,2}|^2}
 =\frac{2\operatorname{Im}(a_1^{*}a_2)}{|a_1|^2+|a_2|^2}
 =\frac{D}{I},
 \label{eq:reflected-polarization}
\end{equation}
where $D$ and $I$ are evaluated from the drive-frequency amplitudes and the sign is defined by rotation about the fixed laboratory $\mathbf e_3$ axis (Supplementary Information, Sec.~\ref{sec:optical-readout}). Linear motion gives $c_r=0$, whereas the two mirror-related rotating states give equal and opposite values. The reflected polarization measures the normalized circular imbalance of the phonon motion and provides a possible experimental probe of spontaneous phonon rotation.

\clearpage
\section*{Methods}
\paragraph{Electronic-structure calculations.}
We use the two-atom fcc primitive cell of MgO and ONCVPSP v3.3.0 pseudopotentials. The wave-function and charge-density cutoffs are 100 and 1200 Ry, respectively. Brillouin-zone integration uses uniform electronic $k$-point meshes~\cite{MonkhorstPack1976}: $10\times10\times10$ for structural optimization and zone-centre DFPT. Frozen-phonon scans and BOMD use an unshifted $8\times8\times8$ mesh at the fixed lattice constant $a=4.25286$~\AA. The SCF convergence threshold for the frozen-phonon calculations is $10^{-12}\,\mathrm{Ry}$ per primitive cell. For the DFPT calculations, we set the self-consistency threshold \texttt{tr2\_ph} to $10^{-16}$.

\paragraph{Comparison of models with two and three modes.}
We sampled the drive frequency and amplitude at $\gamma/\omega_{\rm TO}=0.0045$ and $0.009$. The normalized detuning $(\Omega-\omega_{\rm TO})/\gamma$ ranged from 0.90 to 3.56 and from 1.00 to 2.00, respectively. Across the two scans, the sampled drive amplitudes ranged from approximately $0.72$ to $1.33$ times $F_c^{(2)}$, the two-mode instability threshold reached by increasing the drive from rest at the corresponding frequency and damping. We compared the steady angular momentum magnitudes at matched $\Omega$, $\gamma$, and $F$ for points where both models supported rotating solutions and $F\geq1.1F_c^{(2)}$. Agreement is measured by the absolute difference between the magnitudes of the period-averaged angular momenta, divided by the magnitude for the model with three modes. Thresholds are located by continuing the nonrotating periodic response from rest in $F$ with a Newton shooting method and identifying the first transverse Floquet multiplier with modulus above unity. Reduced detunings and drive intensities use $\lambda_{\rm eff}$ and the harmonic frequency $\omega_{\rm TO}$ of the fitted potential, with $\delta=(\Omega^2-\omega_{\rm TO}^2)/(\gamma\Omega)$ and $p^2=F^2\lambda_{\rm eff}/(\gamma\Omega)^3$.

\paragraph{BOMD implementation.}
The drive envelope is $w(t)=\sin^2[\pi t/(2t_r)]$ for $0\leq t<t_r$ and $w(t)=1$ thereafter, with rise time $t_r=9.658$ ps. The initial velocities vanish, with $(Q_1,Q_2,Q_3)=(0,10^{-3},0)~\text{\AA}\sqrt{\mathrm{amu}}$.

The model and BOMD use fixed isotropic Born effective charges $+Z^*e$ for Mg and $-Z^*e$ for O, with $Z^*=2.0010$ and $e$ the elementary charge. The corresponding mode effective charge is $Z_{\rm mode}=Z^*e/\sqrt{\mu}=0.6442\,e/\sqrt{\mathrm{amu}}$.

A modification of the Quantum ESPRESSO ionic integrator adds the prescribed ionic driving force, linear longitudinal depolarization and velocity damping. The electronic calculations use fixed occupations, no spatial symmetry reduction, an SCF threshold of $10^{-11}$ Ry and a mixing parameter of $0.5$. Charge densities and wave functions are extrapolated to second order. Classical nuclei are propagated with a damped variant of position Verlet~\cite{Verlet1967} using a step of 20 Ry atomic time units ($0.96755$ fs). The two trajectories comprise 56,846 and 82,684 steps, reaching 55 and 80 ps, respectively. The simulations use no thermostat or stochastic force. The fitted-potential comparisons use the same integration scheme and step. Angular momentum is computed as $L_\parallel=Q_1\dot Q_2-Q_2\dot Q_1$ and averaged over each complete drive period.

\paragraph{Finite-wavevector test.}
The six-atom supercell contains 18 vibrational degrees of freedom, corresponding to the six primitive-cell phonon branches at each of the wavevectors $0$ and $\pm\mathbf q_C$. The initial state is obtained by replicating the positions and velocities of the primitive-cell trajectory at 12 ps and adding a displacement-only perturbation. For atom $\kappa$ in cell $l$, the added displacement is $\delta\mathbf u_{\kappa l}=2\operatorname{Re}[\mathbf X_\kappa e^{i\mathbf q_C\cdot\mathbf R_l}]/\sqrt{M_\kappa}$, where $\mathbf q_C$ is the selected wavevector, $\mathbf R_l$ the cell translation, and $\mathbf X_\kappa$ its mass-weighted Bloch amplitude. The seed has norm $\sqrt{\sum_\kappa|\mathbf X_\kappa|^2}=10^{-3}\,\text{\AA}\sqrt{\mathrm{amu}}$ and follows the displacement direction selected by linear propagation over 12--18 ps. We retain the lower-damping drive and its phase and propagate to 55 ps. The supercell electronic mesh is equivalent to a primitive-cell $9\times9\times9$ mesh. A primitive-cell trajectory with that mesh and an unseeded supercell trajectory serve as controls. The uniform optical angular momentum is extracted from the cell-averaged relative displacement. All atoms have the same velocity-damping rate, and the added longitudinal depolarizing field depends only on the supercell-averaged polarization.

\paragraph{Data availability.}
The data supporting the findings of this study are available from the corresponding author upon reasonable request.

\paragraph{Code availability.}
The codes used in this study are available from the corresponding author upon reasonable request.

\paragraph{AI assistance.}
AI tools were used to improve the readability and clarity of the manuscript. The authors reviewed and verified the edited text and take full responsibility for the final content.

\paragraph{Acknowledgements.}
This work was supported by the U.S. Department of Energy, Office of Science, Basic Energy Sciences, under Award No.~DE-SC0024942. Computational support was provided by the National Energy Research Scientific Computing Center (NERSC), a U.S. Department of Energy, Office of Science User Facility located at Lawrence Berkeley National Laboratory, operated under Contract No.~DE-AC02-05CH11231.

\paragraph{Author contributions.}
Z.W. developed the theory, performed the first-principles calculations and simulations, and wrote the manuscript. A.M.R. supervised the project. Both authors discussed the results and revised the manuscript.

\paragraph{Competing interests.}
The authors declare no competing interests.

\clearpage
\setcounter{table}{0}
\renewcommand{\thetable}{S\arabic{table}}
\renewcommand{\theHtable}{S\arabic{table}}
\setcounter{figure}{0}
\renewcommand{\thefigure}{S\arabic{figure}}
\renewcommand{\theHfigure}{S\arabic{figure}}
\setcounter{equation}{0}
\renewcommand{\theequation}{S\arabic{equation}}
\renewcommand{\theHequation}{S\arabic{equation}}
\setcounter{section}{0}
\renewcommand{\thesection}{S\arabic{section}}
\renewcommand{\theHsection}{S\arabic{section}}
\pdfbookmark[0]{Supplementary Information}{supplementary}
\begin{center}
{\Large Supplementary Information}\\[0.6em]
{\large Spontaneous phonon rotation in nonmagnetic $\mathcal P$- and $\mathcal T$-symmetric crystals}\\[0.6em]
Zixun Wang and Andrew M. Rappe
\end{center}

This Supplementary Information gives the derivations that support the main text. Section~\ref{sec:amplitude} derives the amplitude equations and the instability of the linear response. Section~\ref{sec:rotating} derives the rotating states and their stability. Section~\ref{sec:optical-readout} derives the thin-film optical readout.

\section{Amplitude equations and linear response}
\label{sec:amplitude}

In vector form, the equations of motion of the main text with $w=1$ read
\begin{equation}
 \ddot{\boldsymbol q}+\gamma\dot{\boldsymbol q}
 +\omega_0^2\boldsymbol q+4\lambda(\boldsymbol q\cdot\boldsymbol q)\boldsymbol q
 =F\cos\Omega t\,(1,0)^{\mathsf T},\qquad \boldsymbol q=(Q_1,Q_2).
 \label{eq:vector-model}
\end{equation}

Write $\boldsymbol q=\operatorname{Re}[\boldsymbol a(t)e^{-i\Omega t}]$, where $\boldsymbol a=(a_1,a_2)$ varies slowly. Define $N=\boldsymbol a^*\cdot\boldsymbol a$ and $P=\boldsymbol a\cdot\boldsymbol a$. The nonlinear force has the harmonic decomposition
\begin{equation}
 4\lambda(\boldsymbol q\cdot\boldsymbol q)\boldsymbol q
 =\operatorname{Re}\!\left[
 \lambda(2N\boldsymbol a+P\boldsymbol a^*)e^{-i\Omega t}
 +\lambda P\boldsymbol a e^{-3i\Omega t}\right].
\end{equation}
In the weak-damping, weakly nonlinear, near-resonance regime of the main text, $\ddot{\boldsymbol a}$ and $\gamma\dot{\boldsymbol a}$ are higher order than $\Omega\dot{\boldsymbol a}$. Keeping the resonant force gives
\begin{equation}
 \dot{\boldsymbol a}
 =\left[-\frac\gamma2+i\frac{\Omega^2-\omega_0^2}{2\Omega}\right]\boldsymbol a
 -\frac{i\lambda}{2\Omega}(2N\boldsymbol a+P\boldsymbol a^*)
 +\frac{iF}{2\Omega}(1,0)^{\mathsf T}.
 \label{eq:cartesian-amplitudes}
\end{equation}
For $c_\pm=a_1\mp ia_2$, one has $N=(|c_+|^2+|c_-|^2)/2$ and $P=c_+c_-$. The circular projection of the nonlinear term is $(|c_\pm|^2+2|c_\mp|^2)c_\pm$. Rescaling by
\begin{equation}
 \tau=\frac{\gamma t}{2},\quad
 b_\pm=\sqrt{\frac{|\lambda|}{\gamma\Omega}}\,c_\pm,\quad
 \delta=\frac{\Omega^2-\omega_0^2}{\gamma\Omega},\quad
 p=\frac{F\sqrt{|\lambda|}}{(\gamma\Omega)^{3/2}}
\end{equation}
gives the circular amplitude equations of the main text,
\begin{equation}
 \frac{db_\pm}{d\tau}
 =[-1+i(\delta-\varsigma n_\pm-2\varsigma n_\mp)]b_\pm+ip,
 \qquad n_\pm=|b_\pm|^2 ,
 \label{eq:si-circular}
\end{equation}
where $\varsigma=\operatorname{sgn}\lambda$. This derivation fixes the factor of two between the cross-phase and self-phase terms.

The response along the drive direction has $b_+=b_-=b$, $n=|b|^2$, and
\begin{equation}
 b=\frac{ip}{1-i(\delta-3\varsigma n)},\qquad
 p^2=f(n)\equiv n[1+(\delta-3\varsigma n)^2].
 \label{eq:duffing}
\end{equation}
For $Q_1(t)=A\cos(\Omega t-\phi)$ and $Q_2=0$, the amplitude $A=|a_1|$ obeys $n=|\lambda|A^2/(\gamma\Omega)$. Multiple positive roots of Eq.~\eqref{eq:duffing} are distinct periodic responses at the same drive parameters.

Let $b_\pm=b+\eta_\pm$, and resolve perturbations into $u_L=(\eta_++\eta_-)/2$ and $u_T=(\eta_+-\eta_-)/2$, corresponding to displacement perturbations along and perpendicular to the drive. Linearization gives
\begin{equation}
 \begin{aligned}
 \frac{du_L}{d\tau}&=[-1+i(\delta-6\varsigma n)]u_L-3i\varsigma b^2u_L^*,\\
 \frac{du_T}{d\tau}&=[-1+i(\delta-2\varsigma n)]u_T+i\varsigma b^2u_T^*.
 \end{aligned}
\end{equation}
For an equation $du/d\tau=(-1+i\Delta)u+\beta u^*$, the coupled system for $(u,u^*)$ has characteristic equation $(s+1)^2+\Delta^2-|\beta|^2=0$. The longitudinal and transverse growth exponents are therefore
\begin{equation}
 \begin{aligned}
 s_{L,\pm}&=-1\pm\sqrt{9n^2-(\delta-6\varsigma n)^2},\\
 s_{T,\pm}&=-1\pm\sqrt{n^2-(\delta-2\varsigma n)^2}.
 \end{aligned}
 \label{eq:linear-exponents}
\end{equation}
The labels $L,T$ denote longitudinal and transverse perturbations in mode space, rather than longitudinal and transverse optical phonon branches. Physical growth exponents are $\gamma s/2$.

Transverse growth requires $3n^2-4\varsigma n\delta+\delta^2+1<0$. With $h=\varsigma \delta$, the allowed interval is
\begin{equation}
 h>\sqrt3,\qquad
 n_{\rm lo}<n<n_{\rm hi},\qquad
 n_{\rm lo,hi}=\frac{2h\mp\sqrt{h^2-3}}{3}.
 \label{eq:transverse-interval}
\end{equation}
Near resonance this requires $\varsigma(\Omega-\omega_0)>\sqrt3\gamma/2$. In physical coordinates the transverse equation is
\begin{equation}
 \delta\ddot Q_2+\gamma\delta\dot Q_2+
 \left[\omega_0^2+2\lambda A^2+2\lambda A^2\cos(2\Omega t-2\phi)\right]\delta Q_2=0.
\end{equation}
The periodic stiffness couples a transverse amplitude to its complex conjugate. Equation~\eqref{eq:linear-exponents} expresses the competition between this amplification, effective detuning and damping.

The folds of the linear response satisfy $f'(n)=0$, giving
\begin{equation}
 n_{f,-}=\frac{2h-\sqrt{h^2-3}}{9},\qquad
 n_{f,+}=\frac{2h+\sqrt{h^2-3}}{9}.
 \label{eq:folds}
\end{equation}
The smaller intensity $n_{f,-}$ terminates the low-amplitude branch as the drive is increased, at $p_\uparrow^2=f(n_{f,-})$. The larger intensity $n_{f,+}$ gives the lower-drive fold, $p_\downarrow^2=f(n_{f,+})$. Between these two drive values, three linear-response roots coexist. The intermediate root has a growing longitudinal perturbation. The outer roots are longitudinally stable.

For $h>\sqrt3$, $n_{\rm lo}>n_{f,+}$ because $h>\sqrt{h^2-3}$. Thus longitudinal perturbations are stable throughout the transverse-instability interval. At the upper-drive fold, the remaining high-amplitude linear root is
\begin{equation}
 n_j=\frac{2h+2\sqrt{h^2-3}}{9}.
\end{equation}
It lies above $n_{\rm lo}$ when $h>5/\sqrt3$ and remains below $n_{\rm hi}$. Consequently, the nonrotating response reached by quasistatically increasing the drive loses stability by two different routes. For $\sqrt3<h<5/\sqrt3$, the fold jump lands on a transversely stable linear branch, which becomes transversely unstable at the larger drive $f(n_{\rm lo})$. For $h>5/\sqrt3$, the high-amplitude linear root available at the fold is already transversely unstable. The corresponding loss-of-stability threshold along this path is
\begin{equation}
 p_{\rm path}^2(h)=
 \begin{cases}
 f(n_{\rm lo}),&\sqrt3<h\le5/\sqrt3,\\
 f(n_{f,-}),&h\ge5/\sqrt3.
 \end{cases}
 \label{eq:path-threshold}
\end{equation}
This is distinct from the existence boundary of rotating solutions.

\begin{figure}[h]
\centering
\includegraphics[width=89mm]{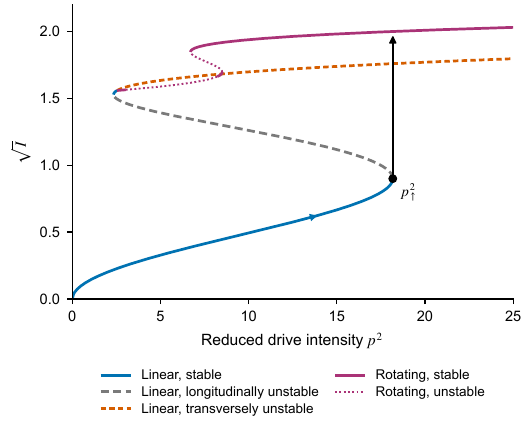}
\caption{\textbf{Onset from rest at large detuning.} Stationary responses of the rotating-wave amplitude equations for hardening anharmonicity ($\varsigma=+1$) at $\delta=7.06$, plotted as $\sqrt I$ with $I=(n_++n_-)/2$. For linear responses $I=n$ and $p^2=n[1+(\delta-3n)^2]$. Rotating responses follow Eq.~\eqref{eq:si-branches}, and their stability follows Eq.~\eqref{eq:si-stability}. As the drive is increased quasistatically from rest, the response follows the low-amplitude linear branch to its upper fold at $p_\uparrow^2$. At the fold, the remaining high-amplitude linear branch is transversely unstable (orange), so the response settles on the stable rotating branch (arrow). Short stable rotating segments also occur near the onset of the rotating branch and near $p^2\simeq8$.}
\label{fig:duffing}
\end{figure}

Supplementary Fig.~\ref{fig:duffing} shows this path for $\varsigma=+1$ and $\delta=7.06$, the reduced detuning of the lower-damping MgO drive. The low-amplitude linear branch ends at its fold. At that drive the high-amplitude linear branch is transversely unstable, and the only stable response is rotating.

The two threshold expressions meet at their minimum,
\begin{equation}
 h_{\rm opt}=\frac5{\sqrt3},\qquad
 p_{\rm path,min}^2=\frac8{3\sqrt3},\qquad
 \frac{\varsigma(\Omega-\omega_0)}{\gamma}\simeq\frac5{2\sqrt3}.
\label{eq:path-threshold-minimum}
\end{equation}
Since $F=(\gamma\Omega)^{3/2}p/\sqrt{|\lambda|}$, the threshold force scales as $\gamma^{3/2}$ at fixed reduced detuning to leading near-resonant order.

\section{Rotating states and stability}
\label{sec:rotating}

For a stationary solution, define $\Delta_\pm=\delta-\varsigma(n_\pm+2n_\mp)$. Equation~\eqref{eq:si-circular} gives $b_\pm=ip/(1-i\Delta_\pm)$ and hence $n_\pm(1+\Delta_\pm^2)=p^2$. Introduce the mean intensity $I=(n_++n_-)/2$, imbalance $D=(n_+-n_-)/2$ and $H=\varsigma \delta-3I$. The two intensity equations become
\begin{equation}
 (I\pm D)[1+(H\pm D)^2]=p^2.
\end{equation}
Their difference gives $D(1+H^2+2IH+D^2)=0$. For a rotating state, $D\ne0$. Using this relation in their sum yields
\begin{equation}
 \begin{aligned}
 D^2&=-1-\delta^2+4\varsigma I\delta-3I^2,\\
 p^2&=2(3I-\varsigma \delta)[1+(2I-\varsigma \delta)^2].
 \end{aligned}
 \label{eq:si-branches}
\end{equation}

The branch relation in Eq.~\eqref{eq:si-branches} implies $I^2-D^2=1+(2I-\varsigma \delta)^2>0$. Together, $D^2>0$ and $3I>\varsigma \delta$ ensure $I>0$, positive circular intensities $n_\pm=I\pm D$, and positive drive intensity $p^2$.

The stationary rotating amplitudes satisfy Eq.~\eqref{eq:si-circular} with $db_\pm/d\tau=0$. Set $\bar n_\pm=|\bar b_\pm|^2=I\pm D$. To first order in $\delta b_\pm$, their perturbations obey
\begin{equation}
\begin{aligned}
\frac{d\,\delta b_\pm}{d\tau}
={}&\left[-1+i\left(\delta-2\varsigma\bar n_\pm-2\varsigma\bar n_\mp\right)\right]\delta b_\pm\\
&-i\varsigma\bar b_\pm^{\,2}\delta b_\pm^*
-2i\varsigma\bar b_\pm
\left(\bar b_\mp^*\delta b_\mp+\bar b_\mp\delta b_\mp^*\right).
\end{aligned}
\label{eq:supp-linearization}
\end{equation}
Separating real and imaginary parts gives the real $4\times4$ Jacobian $J$ for perturbations of the rotating solution. Define $H=\varsigma \delta-3I$ and $C=36I^2-32\varsigma I\delta+7\delta^2+3$.

To evaluate its characteristic polynomial, write $\bar b_\pm=\sqrt{\bar n_\pm}e^{i\theta_\pm}$, where $\theta_\pm$ are the stationary phases. Introduce real perturbation coordinates $u_\pm$ and $v_\pm$ through $\delta b_\pm=e^{i\theta_\pm}(u_\pm+iv_\pm)$. This constant change of coordinates preserves the eigenvalues. In the ordered coordinates $(u_+,v_+,u_-,v_-)$, the transformed Jacobian is
\begin{equation}
\widetilde J=
\begin{pmatrix}
-1&-\varsigma(H+D)&0&0\\
\varsigma(H-2I-D)&-1&-4\varsigma\sqrt{I^2-D^2}&0\\
0&0&-1&-\varsigma(H-D)\\
-4\varsigma\sqrt{I^2-D^2}&0&\varsigma(H-2I+D)&-1
\end{pmatrix}.
\label{eq:supp-jacobian}
\end{equation}
We seek perturbations $(u_+,v_+,u_-,v_-)^{\mathsf T}=\mathbf w e^{s\tau}$, where $\mathbf w$ is a constant vector. A nonzero eigenmode requires $\det(s\mathbb I_4-\widetilde J)=0$, with $s$ the dimensionless growth exponent and $\mathbb I_4$ the identity matrix. The branch relation in Eq.~\eqref{eq:si-branches} gives $D^2=-1-H^2-2HI$, while $C=7H^2+10HI+3I^2+3$. Using these identities and $\varsigma^2=1$, the characteristic polynomial becomes
\begin{equation}
\begin{aligned}
P(s)&\equiv\det(s\mathbb I_4-J)\\
&=s^4+4s^3+4(2+H^2)s^2+8(1+H^2)s+4D^2C.
\end{aligned}
\label{eq:supp-polynomial}
\end{equation}
Thus the stability test is the same for either sign of the quartic coefficient when expressed in $H$, $I$ and $D$.

For a real monic quartic $P(s)=s^4+a_1s^3+a_2s^2+a_3s+a_4$, where $a_1,\ldots,a_4$ denote its coefficients, the Routh--Hurwitz criterion~\cite{si:Hurwitz1895} places all roots in the left half-plane precisely when
\begin{equation}
 a_1>0,\qquad
 a_1a_2-a_3>0,\qquad
 a_1a_2a_3-a_3^2-a_1^2a_4>0,\qquad
 a_4>0.
\end{equation}
For Eq.~\eqref{eq:supp-polynomial}, the first two conditions hold automatically because $a_1=4$ and $a_1a_2-a_3=8(3+H^2)>0$. The remaining expressions are
\begin{equation}
\begin{aligned}
a_4&=4D^2C,\\
a_1a_2a_3-a_3^2-a_1^2a_4
&=64\left[(1+H^2)(3+H^2)-D^2C\right].
\end{aligned}
\end{equation}
A rotating branch has $D^2>0$, so these conditions reduce to the stability criterion used in the main text:
\begin{equation}
 C>0,\qquad (1+H^2)(3+H^2)>D^2C .
 \label{eq:si-stability}
\end{equation}
The corresponding growth exponents in physical time are $\gamma s/2$ because $\tau=\gamma t/2$. Both mirror-related branches have the same stability, since the polynomial depends on $D^2$.

For the section $\varsigma=+1$, $\delta=2$ shown in the main text,
\begin{equation}
 D^2=(I-1)(5-3I),\qquad
 p^2=2(3I-2)[1+(2I-2)^2].
\end{equation}
The rotating branch has $1<I<5/3$ and $dp^2/dI=2C>0$, with $C=36I^2-64I+31>0$. Writing $\xi=I-1$, the second stability expression is
\begin{equation}
 (1+H^2)(3+H^2)-D^2C
 =189\xi^4+60\xi^3+83\xi^2+30\xi+8>0.
\end{equation}
Thus both rotating branches are locally stable throughout $2<p^2<50/3$.

\section{Thin-film optical readout}
\label{sec:optical-readout}

Let $\mathbf e_1,\mathbf e_2$ be orthogonal unit vectors along the mode-charge directions and $\mathbf e_3=\mathbf e_1\times\mathbf e_2$. Consider a suspended film illuminated normally along $\mathbf e_3$, with uniform in-plane phonon motion and equal mode charges $Z_{\rm mode}$ along $\mathbf e_1$ and $\mathbf e_2$. The thickness $\ell$ is much smaller than the optical wavelength in the medium and the penetration depth. We retain the phonon contribution to reflection, treating a single uniformly rotating domain without a substrate or background electronic polarization.

The sheet polarization and sheet current are
\begin{equation}
 \mathbf P_s=N_sZ_{\rm mode}\mathbf Q_\perp,\qquad
 \mathbf K=\dot{\mathbf P}_s,\qquad
 N_s=\frac{\ell}{V_c},
 \label{eq:sheet-polarization}
\end{equation}
where $V_c$ is the primitive-cell volume and $\mathbf Q_\perp=Q_1\mathbf e_1+Q_2\mathbf e_2$ is the mass-weighted transverse displacement vector per cell. A current sheet in vacuum radiates equally to both sides. Tangential electric-field continuity and the magnetic-field jump condition give
\begin{equation}
 \mathbf E_r(t)=-\frac{\mathbf K(t)}{2\epsilon_0c}
 =-\frac{\dot{\mathbf P}_s(t)}{2\epsilon_0c},
 \label{eq:sheet-radiation}
\end{equation}
where $\epsilon_0$ is the vacuum permittivity and $c$ is the speed of light.

At the drive angular frequency $\Omega$, write
$Q_j(t)=\operatorname{Re}[a_je^{-i\Omega t}]$ for $j=1,2$.
The complex reflected amplitudes $\widetilde E_{r,j}$ along $\mathbf e_j$ are therefore
\begin{equation}
 \widetilde E_{r,j}=i\alpha a_j,\qquad
 \alpha=\frac{\Omega N_sZ_{\rm mode}}{2\epsilon_0c}.
 \label{eq:reflected-amplitudes}
\end{equation}
Using the Stokes parameters~\cite{si:BornWolf1999}, with the sign defined by rotation about the fixed laboratory $\mathbf e_3$ axis, the reflected degree of circular polarization is
\begin{equation}
 c_r=
 \frac{2\operatorname{Im}(\widetilde E_{r,1}^{*}\widetilde E_{r,2})}
 {|\widetilde E_{r,1}|^2+|\widetilde E_{r,2}|^2}
 =
 \frac{2\operatorname{Im}(a_1^*a_2)}
 {|a_1|^2+|a_2|^2}.
 \label{eq:reflected-stokes}
\end{equation}

For circular intensities $n_\pm=\mathcal N|a_1\mp ia_2|^2$, where $\mathcal N$ is the common positive normalization factor used in the main text, the mean intensity and imbalance are
\begin{equation}
 \begin{aligned}
 I&=\frac{n_++n_-}{2}=\mathcal N(|a_1|^2+|a_2|^2),\\
 D&=\frac{n_+-n_-}{2}=2\mathcal N\operatorname{Im}(a_1^*a_2).
 \end{aligned}
\end{equation}
The common factors cancel, giving
\begin{equation}
 \boxed{c_r=\frac{D}{I}.}
 \label{eq:optical-readout}
\end{equation}
Thus the reflected polarization measures the normalized circular imbalance at the drive frequency and changes sign between mirror-related rotating states.

\renewcommand{\refname}{Supplementary References}

\end{document}